\documentclass[letterpaper,twocolumn,10pt]{article}
\ifdefined\pdfoutput\pdfoutput=1\fi

\usepackage{array}
\usepackage{times}
\usepackage{usenix}
\usepackage{setspace}
\usepackage[pdftex]{graphicx}
\usepackage{multirow}
\usepackage{tcolorbox}
\usepackage{amsmath}
\usepackage{amsthm}
\usepackage{centernot}
\usepackage{amssymb}
\usepackage{alltt}
\usepackage{listings}
\usepackage[position=bottom]{subfig}
\usepackage{breakurl}
\usepackage{fancyvrb}
\usepackage{relsize}
\usepackage{soul}
\usepackage{array}
\usepackage{booktabs}
\usepackage{enumitem}
\usepackage{currfile}
\usepackage{tikz}
\usepackage{pbox}
\usepackage{xstring}
\usepackage{xspace}
\usepackage{epstopdf}
\usepackage{graphicx}
\usepackage{float}
\usepackage{makecell}
\usepackage{url}
\usepackage{algorithm}
\usepackage{algpseudocode}
\usepackage{cmtt}
\usepackage{tabularx}
\usepackage[symbol]{footmisc}

\usepackage{xcolor}
\usepackage{colortbl}
\usepackage{hyperref}

\definecolor[named]{ACMPurple}{cmyk}{0.55,1,0,0.15}
\hypersetup{
  colorlinks,
  linkcolor={green!80!black},
  citecolor={ACMPurple},
  urlcolor={blue!70!black}
}

\algnewcommand\algorithmicforeach{\textbf{for each}}
\algdef{S}[FOR]{ForEach}[1]{\algorithmicforeach\ #1\ \algorithmicdo}
\makeatletter
\newcommand{\mybox}[1]{%
  \setbox0=\hbox{#1}%
  \setlength{\@tempdima}{\dimexpr\wd0+4pt}%
  \begin{tcolorbox}[colback={blue!50},boxrule=0.1pt,arc=2pt,
      left=1pt,right=0pt,top=1pt,bottom=1pt,boxsep=0pt,width=\@tempdima]
    #1
  \end{tcolorbox}
}
\makeatother

\makeatletter
\def\url@leostyle{%
  \@ifundefined{selectfont}{\def\UrlFont{\sf}}{\def\UrlFont{\small\ttfamily}}}
\makeatother
\floatstyle{boxed}
\newfloat{aside}{bth!}{lop}
\floatname{aside}{Aside}

 \usetikzlibrary{calc}
\makeatletter
\def\mfontsize{\f@size}

\makeatother

\makeatletter
\renewcommand{\paragraph}{\@startsection{paragraph}{4}{\z@}%
  {-.15\baselineskip \@plus -.6\p@ \@minus -.06\p@}%
  {-2.1\p@}%
  {\normalfont\normalsize\bfseries}}
\makeatother

\makeatletter
\def\@maketitle{\newpage
 \begin{center}%
  {\Large\bf \@title \par}%
  \vskip 0.1in
  {\large\it
   \lineskip .5em
   \begin{tabular}[t]{c}\@author
   \end{tabular}\par}%
 \end{center}%
 \par
 \vskip 0.2em
}
\makeatother

\newlength{\tempa}

\makeatletter
\newcommand{\sqbox}{%
    \collectbox{%
        \@tempdima=\dimexpr\width-\totalheight\relax
        \ifdim\@tempdima<\z@
            \fbox{\hbox{\hspace{-.5\@tempdima}\BOXCONTENT\hspace{-.5\@tempdima}}}%
        \else
            \ht\collectedbox=\dimexpr\ht\collectedbox+.5\@tempdima\relax
            \dp\collectedbox=\dimexpr\dp\collectedbox+.5\@tempdima\relax
            \fbox{\BOXCONTENT}%
        \fi
    }%
}
\makeatother

\begin{document}
\newcommand{\captionText}[2]{\textbf{#1} \textit{{#2}}}
\newcommand{\mycaption}[3]{\caption{\captionText{#2}{#3}}\label{#1}}

\newcommand{\sref}[1]{\S\ref{#1}}
\newcommand{\quotes}[1]{``#1''}

\newcommand{\approachnamenormal}{{PACE}}
\newcommand{\approachname}{\mbox{\textsc{\fontsize{9.2}{5}\selectfont Pace}}}
\newcommand{\absnamefull}{stable and reader-resolvable references}
\newcommand{\absnameplain}{{SRef}}
\newcommand{\qnameplain}{{Q-SRef}}
\newcommand{\absname}{\mbox{\textsc{\fontsize{9.2}{5}\selectfont \absnameplain}}}
\newcommand{\qname}{\mbox{\textsc{\fontsize{9.2}{5}\selectfont \qnameplain}}}

\date{}
\title{\LARGE {\approachnamenormal: Resolving the Metadata-Layer Tradeoff in Object-Store-Backed Systems}}

\author{
{\rm Emaan Atique},
{\rm Michael Noguera},
{\rm Aishwarya Ganesan},
{\rm Ramnatthan Alagappan}\\
University of Illinois Urbana-Champaign
}

\maketitle

\noindent
\textbf{\em Abstract.} Modern data systems increasingly store data in cloud object stores and maintain a separate {\em metadata layer} that references the data objects. The metadata layer significantly influences the overall system's cost, operational simplicity, latency, and guarantees, but existing designs compromise on at least one of these. We propose \approachname, a new approach to building object-store-backed systems that achieves all four. \approachname\ runs the metadata layer as a write-ahead log atop cloud storage services for low cost and operational simplicity, but reduces latency by publishing metadata references {optimistically}, before their target data becomes durable. \approachname\ systems safely handle the resulting dangling references via {\em stable and reader-resolvable references} (\absname): readers resolve dangling references to safe defaults, and newly introduced conditional-write primitives in object stores enable making this resolution stable. We also build a version of \absname\ that ensures stability in composed-quorum data planes. We build two \approachname\ systems, streaming and version control, and demonstrate their latency and cost benefits.
\section{Introduction}
\label{sec-intro}

Modern data systems increasingly use cloud object stores as their data plane. Today, databases~\cite{neon, tidb-x}, warehouses~\cite{clickhouse-smt, doris}, streaming engines~\cite{k2, warpstream}, and even version control systems~\cite{cursorgit, enroute} are built atop S3~\cite{s3} and other object stores~\cite{azureblob, gcs, r2}. In these systems, compute servers run application logic, while data is stored in an object store instead of on local disks. We call this popular class of systems {\em object-store-backed} data systems. These systems are on the rise because object stores offer unlimited storage, let compute scale independently, and provide fault tolerance for data at low cost.

While object storage provides scalable, durable storage for data, these systems also need to organize and locate that data within an application-specific keyspace. These systems therefore maintain a {\em metadata plane}, which maps application-level keys to data objects (or byte ranges within them). Typically, a system first writes data objects and then updates the metadata to reference them before acknowledging writes. For example, in a streaming engine, a compute broker batches records into a data object and writes it to object store. The metadata layer then assigns stream positions to the records and maintains a map of positions to byte ranges within the data object.

Unfortunately, existing approaches to realizing the metadata layer lead to unsavory tradeoffs for the overall system. One option is to store the metadata in a self-hosted database like FoundationDB~\cite{foundationdb}, but this incurs high operational burden and cost~\cite{logdrive}. Managed cloud databases such as DynamoDB~\cite{dynamodb, dynamodb-aws} alleviate the operational burden; however, this option is expensive, prohibitively so~\cite{logdrive}. We find that if metadata is directly stored on DynamoDB, the metadata layer accounts for 70\% of the overall cost of a streaming system.

Another emerging approach builds the metadata layer as a {\em write-ahead log (WAL) atop cloud storage services}~\cite{logdrive} like S3 or DynamoDB. With S3, this design is popularly known as \quotes{WAL on S3} and is increasingly adopted in production systems~\cite{wal-on-s3, cursor-continuity-infoq}. Here, a few stateless metadata servers batch metadata updates, write them to the WAL, and then construct local state by replaying the WAL. This option greatly reduces overall cost because the WAL design amortizes per-request charges via batching.
Unfortunately, a WAL-based metadata layer adds significantly to latency: a metadata update must wait to be batched and then for the WAL write to complete, which is especially slow on object storage. We find that in a streaming system, compared to directly using DynamoDB, the WAL approach reduces the overall system cost by 67\%, but it increases latency by 41\%. To alleviate such high latencies, some production systems asynchronously write the metadata after acknowledging writes~\cite{warpstream-lazylog}. Unfortunately, this approach forgoes consistency guarantees; for example, it violates linearizable ordering in streaming systems~\cite{warpstream-lazylog}.

{In essence, the design of the metadata layer largely determines the overall system's cost, operational simplicity, latency, and consistency guarantees, but existing designs compromise on at least one of these. We thus ask: {\em how can we design the metadata layer so that the overall system is cheap, operationally simple, fast, and strongly consistent, all at once?}}

We propose \approachname\footnote[2]{\approachname\ enables object-store-backed data systems to be \underline{p}erformant, \underline{a}ffordable, \underline{c}onsistent, and \underline{e}asy to operate.}, a new approach to building object-store-backed systems that rethinks the metadata layer. For low cost and operational simplicity, \approachname\ runs the metadata layer as a WAL atop cloud storage services. But such a layer increases overall latency. To reduce latency, \approachname\ makes a small but consequential change: it allows metadata references to be {\em dangling}. Usually, metadata references are published {\em pessimistically}, only after their target data objects are durable; this ensures that references always point to durable data. \approachname\ instead allows references to be published {\em optimistically}, before their target data becomes durable, and hence be dangling. This enables the system to overlap the metadata-reference write with the data-object write, reducing latency. A write is still acknowledged only after both writes complete.

Dangling references, however, pose a problem: a reader may encounter a reference whose target data object does not (yet) exist. If the reader waits for the data to become durable, it can block indefinitely, because the writer may have failed. Simply skipping the reference is also incorrect, because the write could just be slow and after a reader skips the reference, the delayed write could succeed, violating correctness. For example, in streaming, if a reader skips a dangling reference and if the data write finishes after that, the reader misses those records that were part of the stream, whereas a different reader could see those additional records. How can a \approachname\ system safely make progress when references can be dangling?

\approachname\ addresses this problem via {\em \underline{s}table and reader-resolvable \underline{ref}erences} (\absname), a new type of metadata reference. \absname\ enables the system to make progress by allowing {\em readers} to resolve a dangling reference to an application-specific default value (e.g., a {no-op} record in streaming or an {empty commit} in Git). To guarantee safety, \absname\ ensures that once resolved, the underlying value remains {\em stable}, i.e., it cannot be subsequently changed (e.g., by a delayed writer or another reader). We realize that the {\em conditional-write} primitives, now supported by all major cloud object stores\footnote[3]{S3 added this support only in late 2024~\cite{s3-conditional-writes, s3-conditional-writes-etag}.}, offer a neat solution to stable resolution. Both the readers resolving a dangling \absname\ and the writer use conditional writes to create the target data object only if it does not already exist. If a reader creates the object with default value, the delayed data write cannot replace it. If the writer installs the original data first, the default-resolution write fails, upon which the reader retrieves the actual data.

To realize stable resolution, \absname\ fundamentally requires the target data object to behave as a {\em write-once register} (WOR). In many data planes (e.g., S3 and Azure Blobs), conditional writes readily provide this. However, a few data planes by themselves do not provide the WOR semantics. For example, some systems use S3 Express~\cite{s3express}, which stores an object in only one availability zone. To tolerate zone failures, these systems write to a quorum of S3 Express objects in different zones~\cite{logdrive, warpstream}. Here, each object replica can be conditionally written and thus is individually a WOR, but the {\em composed} quorum object is {\em not}.

We thus build \qname, a version of \absname\ that makes a composed quorum object behave as a WOR. At a high level, \qname\ treats each composed quorum object as a Paxos instance~\cite{lamport2001paxos}, with the writer and the resolving readers as proposers and the object replicas as acceptors. However, Paxos as-is requires two rounds of object-store writes for every data write, increasing latency and cost. Our key observation is that the proposers of a data object are not alike. The writer is the one that names the object and publishes the reference to it. Readers, in contrast, learn about the object only through this reference and propose only to resolve it. This asymmetry allows \qname\ to build on an insight from Mencius~\cite{mencius} and EPaxos~\cite{epaxos}, which let a designated proposer skip Paxos' first round. These protocols designate such a proposer by statically assigning instances to servers. \qname\ needs no such assignment: the writer is {\em naturally} this proposer. Thus, the writer uses the {\em lowest} proposal number and completes a data write in a single round of conditional writes. Only the rare readers that resolve a dangling reference run both rounds, with higher proposal numbers.

We have built a streaming engine and a version control system using the \approachname\ approach. In streaming, compared to a baseline that runs the metadata WAL atop S3 and publishes references pessimistically, \approachname\ reduces append and end-to-end (e2e) latency by 39\% and 34\%, respectively. \approachname\ comes within 2\% of the append latency of asynchronous metadata updates while providing stronger guarantees; asynchronous updates, moreover, do not reduce e2e latency. \approachname's benefits hold with the WAL atop DynamoDB and with a composed-quorum data plane. The pessimistic baseline can lower its latency by batching less, but this increases its cost; for the same latency, \approachname\ incurs 46\% lower cost. In version control, \approachname\ reduces push and push-to-fetch latency, two metrics critical for coding agents~\cite{openai-git}, by 31\% and 24\%, respectively.

\vspace{0.03in}
\noindent
\textbf{Contributions.} This paper makes four contributions.
\begin{itemize}[noitemsep,nolistsep,topsep=0pt,parsep=0pt,partopsep=0pt,leftmargin=*]
  \setlength\itemsep{0em}
  \item We present \approachname, an approach to build object-store-backed systems. \approachname\ runs the metadata layer as a WAL atop cloud storage for operational simplicity and cost but reduces latency by allowing metadata references to be dangling.
  \item We introduce \absname, which allows readers to stably resolve dangling references to safe application defaults using new object-store conditional write primitives.
  \item We build \qname, a version of \absname\ for composed-quorum data planes. \qname\ lets writers complete a data write in a single round of object-store writes while ensuring stable resolution.
  \item We design two \approachname\ systems, a streaming engine and a version-control system, and demonstrate their benefits.
\end{itemize}

\setlength{\tempa}{\tabcolsep}
\newcolumntype{C}[1]{>{\centering\arraybackslash}p{#1}}
\newcolumntype{M}[1]{>{\centering\arraybackslash}m{#1}}
{
\setlength{\tabcolsep}{1.5pt}
\begin{table*}[t]
\footnotesize
\centering
\setlength{\aboverulesep}{0pt}
\setlength{\belowrulesep}{0pt}
\begin{tabular}{
    M{1.8cm}|M{2.7cm}|M{4.5cm}|M{4.2cm}|M{4cm}
}
\hline
\textbf{Class} &
\textbf{System} &
\textbf{Object-store based data plane} &
\textbf{Metadata mapping to data} &
\textbf{Metadata layer implementation} \\
\hline

\multirow{3}{*}{Streaming}
& K2/Freight~\cite{logdrive, k2}
& Batch of records written as S3 objects
& Per-topic ordered DataRefs $\rightarrow$\par S3 object byte range
& State machine over a shared log on cloud storage (S3 or DynamoDB) \\
\cmidrule{2-5}
& WarpStream~\cite{warpstream}
& Batch of records written as S3 objects
& (topic,position) $\rightarrow$ object byte range
& Managed metadata service \\
\hline

\multirow{1}{*}{Queue}
& OpenData Buffer~\cite{opendata-buffer}
& Producers write batch objects to S3
& Batch seq \# $\rightarrow$ batch-object location
& Object store: a manifest on S3 \\
\hline

\multirow{2}{*}{OLAP}
& ClickHouse Cloud~\cite{clickhouse-smt}
& Rows written as MergeTree parts to S3
& Table/version $\rightarrow$ active parts
& Self-operated Raft cluster~\cite{clickhouse-keeper} \\
\cmidrule{2-5}
& Apache Doris~\cite{doris}
& MemTables flushed as segment files
& Tablet $\rightarrow$ segments
& Servers over FoundationDB~\cite{doris-deploy} \\
\hline

\multirow{1}{*}{Version control}
& Cursor Continuity~\cite{cursorgit}
& Git packfile written as S3 object
& Index of ordered S3-object pointers
& Object store: index object on S3 \\

\hline
\end{tabular}
\mycaption{tab:data-metadata-separation}{Object-Store-Backed Data Systems.}{\footnotesize}
\end{table*}
}
\section{Background and Motivation}
\label{sec-bgmot}

Object-store-backed systems use cloud object stores as their primary data plane. Compute servers execute application logic, while data is stored as objects in services like S3~\cite{s3} or Azure Blobs~\cite{azureblob}. As shown in Table~\ref{tab:data-metadata-separation}, this architecture is increasingly used in many classes of data systems: databases~\cite{neon, tidb-x}, warehouses~\cite{clickhouse-smt, doris}, streaming engines~\cite{k2, aiven, warpstream}, and version control systems~\cite{cursorgit, enroute}.

\subsection{Why Object-Store-Backed Data Planes?}

Traditionally, data systems store data on disks attached to compute servers. To tolerate failures, the system maintains replicas of the data. As data grows, the system must provision more storage and redistribute data among servers.

Object-store-backed systems delegate much of this storage management to the object store, offering three benefits. First, cloud object stores provide unlimited storage capacity: applications can grow their datasets without provisioning disks. Second, compute can scale independently of storage: a system can add or remove compute servers to match the demand while retaining the data in object storage. Third, object storage leads to lower cost. Since object stores provide durability and fault tolerance, the data system need not maintain its own data replicas across compute servers. This avoids the inter-fault-domain transfers required for replication, which contribute substantially to the cost of cloud deployments~\cite{logdrive, warpstream}.

The above benefits are increasingly important as LLM-powered agents generate and manipulate more data. Coding agents, for example, commit code at rates that increase the storage and request load on version control systems~\cite{entire}. To handle this explosion, recent Git systems at OpenAI~\cite{openai-git}, GitHub~\cite{github-git}, and others~\cite{cursorgit, enroute} have moved to a design where repository data is maintained entirely on object storage and stateless compute servers serve Git operations.

\subsection{Object-Store-Backed System: Typical Architecture}

Object-store-backed systems store application data as large objects (third column of Table~\ref{tab:data-metadata-separation}). For example, in streaming engines such as K2/Freight~\cite{logdrive, k2} and WarpStream~\cite{warpstream}, compute brokers batch incoming records across streams (e.g., Kafka topic partitions) and write each batch as an object. Batching amortizes the cost of object-store requests across many small application writes. Other systems follow the same pattern with different units: OLAP systems store groups of rows in data files; version control systems like Cursor Continuity~\cite{cursorgit} store the Git packfile received in a push, which bundles many commits, trees, and files, as an object.

\paragraph{The Metadata Plane.} The data plane provides fault-tolerant, durable storage for objects. However, the data within these objects must be organized in an application-specific manner so that applications can locate and access the data they need. For example, a streaming engine must assign positions to records and locate them by those positions. Similarly, an OLAP system must identify the data files belonging to a table. Likewise, version-control systems must order commits. Object-store-backed systems therefore maintain a {\em metadata plane}, which establishes the required ordering and maps application-specific keys to data objects or byte ranges within them.

The fourth column of Table~\ref{tab:data-metadata-separation} shows these mappings. In streaming, K2/Freight maintains a per-topic ordered sequence of references that point to byte ranges in data objects~\cite{logdrive}; WarpStream's metadata is similarly a fine-grained index that maps a topic and stream position to the byte range containing the record in a data object~\cite{warpstream}. This structure allows consumers to read records at specific stream offsets from a topic. In version control, Cursor Continuity maintains an ordered index of pointers to the objects containing repository pushes, defining which updates form the repository history~\cite{cursorgit}.

\paragraph{Write Path.} Typically, an object-store-backed system first writes the data objects and then updates the metadata to reference them; a write is acknowledged only after both the data write and the metadata update complete. This ordering ensures that published references always point to durable data. For example, in streaming, a compute broker first writes a batch of records to object storage. Once the data is durable, the broker contacts the metadata layer, which assigns stream positions and publishes a reference that maps them to the records' byte ranges~\cite{logdrive}. Similarly, in Cursor Continuity, a Git push first uploads the packfile as a data object; the system then records a pointer to that data object in the ordered index~\cite{cursorgit}. The other systems in Table~\ref{tab:data-metadata-separation} follow the same order. Readers use the metadata to identify the required objects or byte ranges and retrieve the corresponding data.

\subsection{Metadata-Plane Design $\rightarrow$ System Tradeoffs}
\label{bgmot-ml}

Existing systems adopt different options to implement the metadata layer (last column of Table~\ref{tab:data-metadata-separation}). We examine the cost, operational burden, and latency of these choices, and then consider asynchronous metadata updates, which reduce write latency at the expense of consistency guarantees.

\begin{figure*}[t]
\centering
\begin{minipage}[t]{172bp}
\centering
\includegraphics{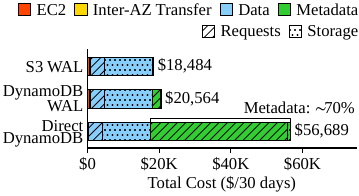}
\mycaption{fig-bgmot-monthlycost}{Overall Costs with Different Metadata Planes.}{\footnotesize We model 5 brokers across availability zones (AZs), 4 in a different AZ than the metadata server. We assume one week of data retention, the default in many streaming engines~\cite{retention-kafka,retention-redpanda,retention-google-pubsub}. }
\end{minipage}\hfill
\begin{minipage}[t]{128bp}
\centering
\includegraphics{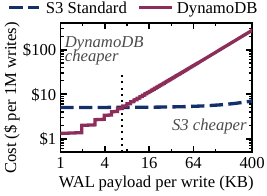}
\mycaption{fig-bgmot-costcrossover}{WAL Payload Size vs. Cost.}{\footnotesize Cost of 1M WAL writes on S3 and on DynamoDB, with each write retained for one week.}
\end{minipage}\hfill
\begin{minipage}[t]{178bp}
\centering
\includegraphics{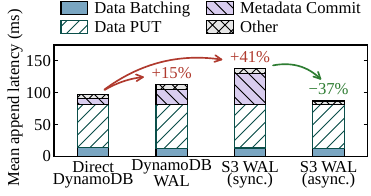}
\mycaption{fig-bgmot-latency}{Metadata Layer Impacts Overall Latency.}{\footnotesize Mean latency at 1M ops/s, with an S3 data plane. The first three bars compare different metadata-layer options; the last bar shows the WAL over S3 with asynchronous metadata updates.}
\end{minipage}
\end{figure*}

\paragraph{Metadata Directly in a Database.} One option to realize the metadata layer, as used in Doris~\cite{doris}, is to store the metadata directly in a self-operated database such as FoundationDB~\cite{foundationdb} or etcd~\cite{etcd}. Unfortunately, this approach requires operating a separate stateful cluster, which increases operational burden~\cite{logdrive}. The cluster must also have sufficient capacity to serve metadata requests as workloads grow, increasing costs.

Managed cloud databases such as DynamoDB~\cite{dynamodb, dynamodb-aws} avoid the need to operate a metadata cluster. However, they can be expensive because the metadata layer performs frequent reads and writes, each of which incurs a service charge. Recent work reports that storing metadata directly on DynamoDB can account for 75\% of the overall system cost~\cite{logdrive}. We confirm this by modeling an object-store-backed streaming engine. We model a workload that ingests 1M records/s, with 1KB records grouped into 4MB batches, and reads each record three times (a 1:3 write-to-read ratio as in ~\cite{logdrive}). We compare the cost of three configurations that differ only in how they store metadata: directly on DynamoDB, in a WAL over DynamoDB, and in a WAL over S3 (we describe the WAL-based designs below); all of them use S3 as their data plane. As shown in Figure~\ref{fig-bgmot-monthlycost}, with metadata stored directly on DynamoDB, the metadata layer accounts for about 70\% of the overall cost.

\paragraph{WAL over Cloud Storage.} An emerging alternative builds the metadata layer as a write-ahead log (WAL) atop a cloud storage service such as S3 or DynamoDB~\cite{logdrive}; with object storage, this design is often called \quotes{WAL on S3}~\cite{wal-on-s3, cursor-continuity-infoq}. In this design, all metadata updates are recorded in a shared WAL, which serves as the durable source of truth for the metadata. One or a few metadata servers batch incoming metadata updates and append each batch to the WAL. These metadata servers hold no authoritative durable state: they reconstruct the metadata state locally by replaying the WAL and serve metadata reads from it. For example, the metadata service of K2/Freight is a state machine replicated over a shared log, which can reside on S3 or DynamoDB~\cite{logdrive}; Cursor Continuity similarly uses a WAL on S3 as the source of truth for repository updates~\cite{cursor-continuity-infoq}. This design delegates metadata durability to the cloud storage service, avoiding a separate metadata database cluster and its operational burden.

The WAL design also greatly reduces cost. Since each WAL write carries a batch of metadata updates, the per-request charges of the storage service are amortized across the updates in the batch. Further, metadata reads are served from the metadata server's local state and therefore incur no per-request charge. As Figure~\ref{fig-bgmot-monthlycost} shows, moving from direct DynamoDB to a WAL over DynamoDB lowers the overall system cost by 64\%. Running the WAL over S3 lowers the overall cost a bit more, to 67\% below direct DynamoDB.

Whether S3 or DynamoDB is cheaper for the WAL depends on the size of the WAL writes, because the two services charge differently: S3 charges a fixed price per write regardless of its size, whereas DynamoDB charges based on the write size. As shown in Figure~\ref{fig-bgmot-costcrossover}, with small payloads, DynamoDB is cheaper, although only by a small amount. With larger payloads, S3 is cheaper, and its advantage grows with the payload. Thus, different applications may want to use different WAL backends based on their payload sizes.

Unfortunately, the cost savings of the WAL approach come at the expense of higher latency. With a WAL, metadata updates are slow for two reasons. First, an update waits at the metadata server to be batched with others. Second, the update commits only after its batch is durably written to the WAL, and this write is slow, especially on object storage. Thus, application writes incur the data write followed by a slow metadata commit. Figure~\ref{fig-bgmot-latency} compares a streaming engine's latency with three metadata configurations (first three bars). The data-write latency remains almost the same in all three. However, their overall latencies vary based on the latency of the metadata writes. Storing metadata directly on DynamoDB is fast and thus results in low overall latency. A WAL over DynamoDB and S3 increase the metadata latency (by 2.7$\times$ and 5.5$\times$) and thus the overall latency by 15\% and 41\%, respectively. Thus, compared to direct DynamoDB, the WAL approach reduces overall cost by up to 67\%, but increases overall latency by up to 41\%. One could reduce latency by reducing metadata batching, but this increases cost (\sref{sec-eval-dynamo}).

\paragraph{Asynchronous Metadata Updates.} One approach that some systems have explored to reduce latency is to acknowledge writes before their metadata updates complete. A writer first persists the data object, acknowledges the write, and then publishes the metadata asynchronously. For example, in WarpStream's lightning topics, records are acknowledged once they are durable in object storage, while the metadata plane assigns stream positions asynchronously~\cite{warpstream-lazylog}. This removes metadata publication from the critical path, reducing latency. This can be seen in Figure~\ref{fig-bgmot-latency} (last bar): asynchronous metadata updates reduce latency by $\sim$37\% over synchronous updates with the WAL over S3. In fact, the WAL over S3 with asynchronous updates offers lower latency than even direct DynamoDB.

However, acknowledging writes before their metadata updates complete compromises the application's ordering and visibility guarantees. In streaming, for example, sequencing records asynchronously can cause the stream order to differ from the linearizable order of appends. In particular, a batch of records $A$ may be acknowledged before another batch $B$ starts, but records in $B$ may be assigned positions earlier than the ones in $A$, violating linearizability~\cite{warpstream-lazylog, linherlihy}. Similarly, in Git-like version control, acknowledging a push before sequencing the push in the metadata WAL could allow a subsequent fetch to return the old branch head, even though the push has succeeded. Thus, asynchronous metadata publication reduces latency, but it weakens the ordering and visibility guarantees.

\definecolor{cellgood}{HTML}{DDEBD6}
\definecolor{cellbad}{HTML}{F7DBD5}
\definecolor{celldepends}{HTML}{FFF2CC}
\begin{table}[t]
\footnotesize
\centering
\setlength{\aboverulesep}{0pt}
\setlength{\belowrulesep}{0pt}
\setlength{\tabcolsep}{2pt}
\begin{tabular}{c|c|c|c|c}
\hline
\textbf{Option} &
\makecell{\textbf{Overall} \\ \textbf{Cost}} &
\makecell{\textbf{Overall} \\ \textbf{Latency}} &
\makecell{\textbf{Ops.} \\ \textbf{Burden}} &
\makecell{\textbf{Strong} \\ \textbf{Guarantees}} \\
\hline
Self-operated database & \cellcolor{cellbad}High & \cellcolor{cellgood}Low & \cellcolor{cellbad}High & \cellcolor{cellgood}$\checkmark$ \\
\hline
Managed database & \cellcolor{cellbad}High & \cellcolor{cellgood}Low & \cellcolor{cellgood}Low & \cellcolor{cellgood}$\checkmark$ \\
\hline
WAL over cloud storage & \cellcolor{cellgood}Low & \cellcolor{cellbad}High & \cellcolor{cellgood}Low & \cellcolor{cellgood}$\checkmark$ \\
\hline
Async. Metadata & \cellcolor{cellgood}Low & \cellcolor{cellgood}Low & \cellcolor{cellgood}Low & \cellcolor{cellbad}$\times$ \\
\specialrule{1pt}{0pt}{0pt}
\approachname\ & \cellcolor{cellgood}Low & \cellcolor{cellgood}Low & \cellcolor{cellgood}Low & \cellcolor{cellgood}$\checkmark$ \\
\hline
\end{tabular}
\mycaption{tbl-meta}{Tradeoffs with Different Metadata-Layer Options.}{\footnotesize }
\end{table}

\paragraph{Summary.} The metadata-plane design determines the overall system's cost, latency, operational simplicity, and guarantees. Table~\ref{tbl-meta} shows that existing options give up at least one of these properties. We next discuss how \approachname\ enables object-store-backed systems to achieve all four together.

\section{\approachnamenormal\ Approach and \absnameplain}
\label{sec-idea}

Our goal is to design the metadata layer so that the overall system achieves low cost, operational simplicity, low latency, and strong guarantees, all at once. Low cost and operational simplicity are critical for object-store-backed systems; in fact, they are the main reasons these systems use object storage for their data plane in the first place. A metadata layer that gives up either one defeats this purpose. For this reason, \approachname\ runs the metadata layer as a WAL atop a cloud storage service such as S3 or DynamoDB. This choice avoids the need to operate a separate database cluster for the metadata and keeps the overall system cost low.

However, a WAL-based metadata layer inherently leads to high latency. The root cause is that metadata references are published {\em pessimistically}: a writer publishes a reference in the metadata layer only after its target data object is durable. While this ordering ensures that published references always point to durable data, it performs the data write and the metadata write one after the other in the critical path. Updating the metadata asynchronously reduces latency, but it compromises guarantees. Our goal is to approximate the latency of the asynchronous approach, without forgoing guarantees.

\subsection{Allowing Dangling References}

To achieve the above goal, \approachname\ gives up a key invariant that existing designs maintain: that a published reference always points to durable data. Instead, \approachname\ allows metadata references to be {\em dangling}. A reference is dangling if its target data object does not exist in the object store, either because the data write has not completed yet or because the writer has failed. Pessimistic publishing and even asynchronous metadata updates rule out dangling references by construction: in both, a reference is published only after its target data object is durable. \approachname, in contrast, allows a writer to publish a reference {\em optimistically}, before its target data object is durable. Since a reference no longer has to point to durable data when published, the metadata write need not wait for the data write. This enables the system to overlap the metadata-reference write with the data-object write, reducing latency.

Figure~\ref{fig-idea-pace} shows the write and read paths in a \approachname\ system. A writer (usually an application server such as a stream broker or a Git server) issues the data-object write and publishes the metadata reference in parallel; the write is acknowledged only after {both} complete. Thus, by the time a write is acknowledged, its data is durable and its reference is published, just as with pessimistic publishing.

\begin{figure}
    \centering
    \includegraphics[width=\columnwidth]{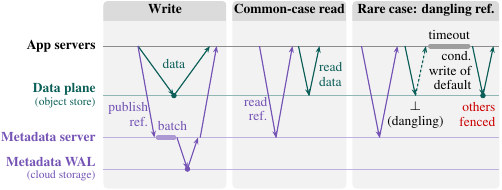}
    \mycaption{fig-idea-pace}{Writes and Reads in a \approachnamenormal\ System.}{\footnotesize}
\end{figure}

Optimistic publishing does not change how reads work in the common case. A reader (again an application server) first reads the metadata reference and then reads its target data object. In most cases, the data write has already completed by the time a reader reads the reference, and so the reader finds the data object; a read thus takes the same time as it does with pessimistic publishing. In fact, because writes complete sooner, data becomes available to readers sooner. This reduces end-to-end latency~\cite{speclog} in streaming engines and push-to-fetch latency~\cite{openai-git} in version-control systems.

In rare cases, however, a reader may find that a reference is dangling. On the one hand, the reader could wait for the data object to become durable. However, if the writer has failed, the reader blocks indefinitely, impacting availability. On the other hand, the reader could skip the reference and move on, but this is unsafe. This is because the write could just be slow: if the delayed data write succeeds after a reader has skipped the reference, that reader misses the data, whereas a different reader that reads later observes it. For example, if a Git server skips a dangling reference and the corresponding data write (containing a commit) completes after that, the server misses the commit; further, another Git server that reads after the write completes observes a different history that includes that commit. Similarly, in streaming, a broker that skips a dangling reference would miss some records of the stream that a different broker would see.
How can a \approachname\ system then safely make progress with dangling references?

\subsection{Stable and Reader-Resolvable References}

We answer the above question via {\em \absnamefull} (\absname). A \absname\ is like a usual metadata reference but for one critical difference: it can be published before its target data object is durable and can thus be dangling. A \absname\ offers two properties that together allow the system to safely make progress with dangling references.
First, a \absname\ is {\em reader-resolvable}: a reader that encounters a dangling \absname\ need not wait indefinitely for the writer; instead, the reader itself can resolve the reference to an application-specific {\em default value}. Second, a \absname\ is {\em stable}: once resolved, its underlying value cannot subsequently change; a \absname\ resolves to either the actual data or the default, and all readers observe the same value.

\absname\ exploits the fact that many data systems admit a {default value} that a reader can safely use in place of missing data. In streaming, for example, a reader can resolve a dangling reference to a {\em no-op} record: consumers simply skip over it and continue processing the records that follow. Similarly, in version control, a reader can resolve a dangling reference to an {\em empty commit}, which changes no files; a client pulling the repository can thus fetch the history with this empty commit and perform subsequent Git operations such as commits and pushes atop it, just as it would atop any other commit.

Reader resolution by itself, however, is not safe. This is because, if the writer is merely slow, its delayed data write could succeed after a reader has resolved the reference to the default, and a later reader would then observe the actual data instead of the default. \absname's stability property avoids this issue: once a reference is resolved, a delayed write cannot take effect. If the data were stored on active storage servers, enforcing this would be straightforward: they could simply reject a delayed write that arrives after the resolution write~\cite{writeguards}. Object storage, however, is passive: it runs no logic on behalf of the system and simply applies the writes it receives.

Fortunately, a recent development in cloud object stores makes it possible to enforce stability even atop passive object storage. Until recently, S3 did not allow a write to be conditioned on the state of its target object; it added support for such {\em conditional writes} only in late 2024~\cite{s3-conditional-writes, s3-conditional-writes-etag}. With this addition, all major cloud object stores now support conditional-write primitives~\cite{s3-conditional-writes, azure-conditional-writes, gcs-conditional-writes, r2-conditional-writes}, and \absname\ builds upon them. A conditional write takes effect only if a precondition on the target object holds. For example, a write can create an object only if it does not already exist, or replace an object only if its current version matches the one that the writer specifies.

In a \approachname\ system, both the writer and the readers resolving a dangling reference use conditional writes to create the target data object only if it does not already exist. If a reader installs the default first, the delayed writer is fenced: its conditional data write fails and the write is not acknowledged to the client; the client can simply retry the failed write. If the writer installs the actual data first, the reader's default write fails, upon which the reader simply retrieves the actual data. The same holds when multiple readers resolve a reference concurrently: only one default write succeeds, and the other readers read the installed value. Thus, regardless of which write succeeds, all readers observe the same value for a \absname. Note that a data object typically holds a batch, and several references may point to byte ranges within it; since the default is installed for the entire object, all of these references resolve to the default.

In practice, readers wait for a timeout before resolving a dangling reference (Figure~\ref{fig-idea-pace}). Resolving right away would needlessly fence a healthy writer whose data write is still in flight, forcing a retry. Waiting too long, however, stalls readers when the writer has indeed failed. We compare different policies for setting the timeout in \sref{sec-eval-grace}.

Fundamentally, what \absname\ requires from the data plane is that the target data object behave as a {\em write-once register} (WOR): it can be written at most once, and once written, its value never changes. In many data planes (e.g., S3 and Azure Blobs), conditional writes readily provide WOR semantics for a data object, and thus \absname\ can be realized as described above. However, a few data planes do not provide WOR semantics by themselves. We next describe how \absname\ can be realized atop such data planes.

\subsection{\absname\ for Composed-Quorum Data Planes}

In some object-store-backed systems, the data plane does not store a data object as a single object. For example, S3 Express~\cite{s3express} stores an object in only one availability zone; thus, to tolerate zone failures, systems store each logical data object as multiple physical S3 Express objects, each in a different zone~\cite{logdrive, warpstream}. Similarly, standard S3 does not synchronously replicate across regions; thus, to tolerate region failures, systems store each data object as multiple S3 objects in different regions~\cite{warpstream}. A data write is issued to these objects in parallel and completes once it succeeds on a quorum (i.e., a majority). We refer to such a logical data object as a {\em composed quorum object} and to its physical objects as its {\em replicas}.

\subsubsection{Composed Quorum Objects Are Not WORs}

Unfortunately, a composed quorum object is not a WOR, even though each of its replicas individually is. For it to behave as a WOR, the writer and resolving readers must agree on a single value, and they must do so as long as a majority is available. A straightforward extension of \absname\ is for the writer and resolving readers to conditionally create the object on a majority. However, when some replicas have failed, the writer and a resolving reader may each succeed on different replicas, with neither reaching a majority. For example, in Figure~\ref{fig-idea-qsref}(a), $R_3$ is unavailable, and the data write and the resolution write have each succeeded on one replica. Here, the reader cannot resolve the reference to data or default {\em even though a majority is available}. This is because the outcome depends on $R_3$: the data write or another reader's default write may have already succeeded on $R_3$, or may succeed there after $R_3$ recovers, and thus reach a majority. The reader must therefore wait until $R_3$ recovers. Thus, the composed quorum object does not behave as a WOR (even though a majority is available).

\begin{figure}[t]
    \centering
    \includegraphics[width=\columnwidth]{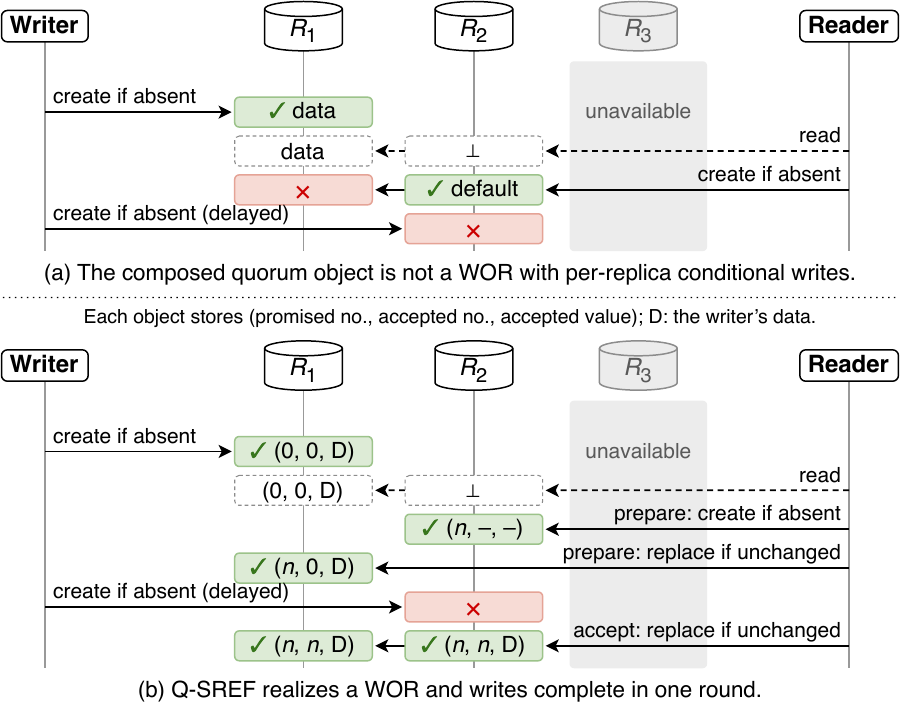}
    \mycaption{fig-idea-qsref}{WOR atop Composed Quorum Objects.}{\footnotesize}
\end{figure}

\subsubsection{\qname: Ideas}

\qname\ is a version of \absname\ for composed quorum objects. A natural solution to realize a WOR atop a quorum of individual WORs is to use single-decree Paxos~\cite{lamport2001paxos}. \qname\ thus treats each composed quorum object as a Paxos instance, where the writer and the resolving readers act as proposers, and the replicas act as acceptors. However, applying Paxos as-is poses two challenges: one minor and one major. First, traditional Paxos acceptors are active (e.g., they reject requests with stale proposal numbers), whereas the replicas here are passive objects. Second, and more critically, Paxos requires multiple rounds of object-store writes for every data write, increasing write latency and cost.

\paragraph{Adapting to Object-Store Primitives.} Prior work adapts Paxos to passive storage~\cite{disk-paxos, giza} by having proposers perform the acceptor's checks. \qname\ does the same, but using {\em only} the conditional-write primitives that today's object stores broadly support: creating an object if it does not exist and overwriting an object if its tag matches the provided one. At a high level, \qname\ maintains the acceptor state within each replica object: the highest proposal number it has promised, and the proposal number and value it has accepted. A proposer first reads the object and does the check that the acceptor would have done. It then updates the object using one of the above conditional primitives.

\paragraph{Single-Round Data Writes.} The major problem remains: a writer must first run a {\em prepare} round to write the promise to a majority, and then an {\em accept} round to write its value to a majority. The additional round of object-store writes increases the data-write latency itself, taking away from the latency that \approachname\ saves by overlapping the data and metadata writes. It also doubles the number of object-store writes, increasing the data-plane cost as most object stores charge per request.

\qname\ instead avoids the prepare round for the writer altogether. Our key observation is that, in object-store-backed systems, the proposers of a data object are not alike. The writer is the one that names the data object and publishes the reference to it; every other proposer is a reader that learns about the object only through this reference and proposes only to resolve it. This asymmetry allows \qname\ to build on an insight from Mencius~\cite{mencius} and EPaxos~\cite{epaxos}, which let a designated proposer of each consensus instance skip the prepare round. The prepare round lets a proposer learn about and block lower-numbered proposals. A proposer with the {\em lowest} possible proposal number has none; it can thus directly run the accept round. This exemption can apply to only one proposer, and all proposers must know in advance which one. Mencius and EPaxos ensure this by statically assigning instances to servers. \qname\ needs no such assignment: each data object {\em naturally} has exactly one writer, and every proposer knows whether it is the writer or a resolving reader. The rare case of resolving readers still runs the two rounds with higher proposal numbers than the writer's.

\subsubsection{\qname\ Protocol}

\begin{algorithm}[!t]
\mycaption{alg-qname}{\qname\ Writes, Reads, and Resolution.}{\footnotesize The object $o_r$ on replica $r$ holds $\langle o_r.\mathit{prom}, o_r.\mathit{accN}, o_r.\mathit{accV} \rangle$: the highest proposal number it has promised, and the proposal number and value it has accepted. \textup{\textsc{Get}} returns $o_r$ ($\bot$ if absent) and its current tag $t_r$; \textup{\textsc{CreateIfAbsent}} and \textup{\textsc{PutIfMatch}} are conditional writes and return the new tag, or fail.}
\footnotesize
\algrenewcommand\algorithmicindent{1.0em}
\algtext*{EndProcedure}
\algtext*{EndIf}
\algtext*{EndFor}
\algtext*{EndLoop}
\begin{algorithmic}[1]
\Procedure{Write}{$\mathit{id}, D$}
  \ForEach{replica $r$ \textbf{in parallel}} \label{alg-q-wcreate}
    \State \Call{CreateIfAbsent}{$r, \mathit{id}, \langle 0, 0, D \rangle$}
  \EndFor
  \If{the creates succeed on a majority} \label{alg-q-wmaj}
    \State \Return \textsc{Ack}
  \EndIf
  \State $v \gets$ \Call{Resolve}{$\mathit{id}, D$} \label{alg-q-wresolve}
  \State \Return \textsc{Ack} \textbf{if} $v = D$ \textbf{else} \textsc{Fail}
\EndProcedure
\Statex
\Procedure{Read}{$\mathit{id}$}
  \State $(o_r, t_r) \gets$ \Call{Get}{$r, \mathit{id}$} for every replica $r$ \label{alg-q-rall}
  \If{a majority of the $o_r$ have accepted the same $\mathit{accN}$} \label{alg-q-rmaj}
    \State \Return that $\mathit{accV}$
  \EndIf
  \State \Call{Wait}{$\mathit{timeout}$}
  \State \Return \Call{Resolve}{$\mathit{id}, \mathit{default}$} \label{alg-q-rresolve}
\EndProcedure
\Statex
\Procedure{Resolve}{$\mathit{id}, v$} \Comment{$v$: value to propose}
  \Loop
    \State $n \gets$ unique proposal number $> 0$ and $>$ any $\mathit{prom}$ seen \label{alg-q-n}
    \State $P \gets \emptyset$ \Comment{prepare round}
    \ForEach{replica $r$ \textbf{in parallel}} \label{alg-q-prep}
      \State $(o_r, t_r) \gets$ \Call{Get}{$r, \mathit{id}$}
      \If{$o_r = \bot$}
        \State $t_r \gets$ \Call{CreateIfAbsent}{$r, \mathit{id}, \langle n, \bot, \bot \rangle$} \label{alg-q-pcreate}
      \ElsIf{$n > o_r.\mathit{prom}$}
        \State $t_r \gets$ \Call{PutIfMatch}{$r, \mathit{id}, t_r, \langle n, o_r.\mathit{accN}, o_r.\mathit{accV} \rangle$} \label{alg-q-pput}
      \EndIf
      \If{the write succeeds} $P \gets P \cup \{r\}$
      \EndIf
    \EndFor
    \If{$P$ is not a majority} \textbf{continue} \Comment{retry with a higher $n$}
    \EndIf
    \If{some $o_r$, $r \in P$, has accepted a value} \label{alg-q-pick}
      \State $v \gets o_r.\mathit{accV}$ with the highest $o_r.\mathit{accN}$
    \EndIf
    \ForEach{replica $r \in P$ \textbf{in parallel}} \Comment{accept round} \label{alg-q-acc}
      \State \Call{PutIfMatch}{$r, \mathit{id}, t_r, \langle n, n, v \rangle$} \label{alg-q-aput}
    \EndFor
    \If{the accepts succeed on a majority of the replicas} \label{alg-q-amaj}
      \State \Return $v$ \Comment{$v$ is chosen}
    \EndIf
  \EndLoop
\EndProcedure
\end{algorithmic}
\end{algorithm}

Algorithm~\ref{alg-qname} shows the pseudocode for writes, reads, and resolving dangling references in \qname.

\paragraph{Writes.} Based on the above idea, \qname\ grants the lowest proposal number to the writer. The writer directly runs the accept round: it conditionally creates the object on each replica, with the actual data as the accepted value and the lowest proposal number in the other two fields (shown as $(0, 0, D)$ in Figure~\ref{fig-idea-qsref}(b)). The write completes once a majority of these creates succeed in one round of object-store writes (lines~\ref{alg-q-wcreate}--\ref{alg-q-wmaj}). If the creates do not succeed on a majority, the outcome is unknown; the writer then resolves the reference itself, proposing its own data, and acknowledges the write only if its data is chosen (line~\ref{alg-q-wresolve}).

\paragraph{Reads and Resolving Dangling References.} To read a data object, a reader reads the object on every replica. If a majority have the same accepted proposal number, the corresponding value has been chosen, and the reader returns it. Otherwise, the reader waits for the timeout and then resolves the reference (lines~\ref{alg-q-rall}--\ref{alg-q-rresolve}).

To resolve a reference, a reader runs both rounds. It proposes the default with a unique proposal number $n$ that is higher than the writer's. In the prepare round, the reader obtains a promise from a majority as follows. If the reader finds that the object does not exist on a replica, it conditionally creates the object with $n$ as the promised number. If the object exists and $n$ is higher than its promised number, the reader conditionally replaces the object, only if its tag (e.g., ETag in S3~\cite{s3-conditional-writes-etag}) matches the one that the reader initially read. This write raises the promised number to $n$ and leaves the accepted value and its proposal number unchanged (lines~\ref{alg-q-prep}--\ref{alg-q-pput}). Note that the conditional create is what fences the writer: once the object exists on a replica, the writer's conditional create fails there.

Once a majority has promised, the reader determines the value to propose. If the promising replicas hold accepted values (the writer's data or a default from an earlier reader), the reader picks the one with the highest accepted proposal number; otherwise, it proposes its default (line~\ref{alg-q-pick}). In the accept round, the reader writes $n$ and this value to each replica. This write is also conditional: it succeeds only if the replica's tag is the one that the reader's promise write produced. Once a majority accept, the value is chosen and the reader returns it (lines~\ref{alg-q-acc}--\ref{alg-q-amaj}). If the reader cannot obtain a majority in either round, it retries with a higher proposal number.

Figure~\ref{fig-idea-qsref}(b) shows how \qname\ handles the scenario in (a). The data write has succeeded only on $R_1$; the reader finds no majority and, after the timeout, starts to resolve the reference with proposal number $n$. The reader first runs prepare: it creates the object on $R_2$ and replaces it on $R_1$, raising $R_1$'s promised number to $n$ while retaining the accepted data. The create on $R_2$ fences the writer: its delayed write fails there. Since the reader's prepare succeeds on a majority, it runs accept. Since the reader finds the writer's data accepted on $R_1$, it proposes the data instead of the default; it then writes $(n, n, D)$ to $R_1$ and $R_2$. The reference is thus resolved even though $R_3$ is unavailable.

\paragraph{Optimizing Reads.} \qname\ avoids reading every replica on each read by maintaining a {\em chosen proposal number} for each reference. Once a writer or reader learns that a value has been chosen, it records the proposal number under which the value was chosen in the metadata layer. Note that this number is only a {\em hint}: it is written off the critical path. A reader first checks for this hint; if it is present, the reader reads only one replica. If the replica's accepted proposal number is at least the chosen proposal number, the reader returns the replica's accepted value; this is safe because any value accepted under such a number is the chosen value. Otherwise, the replica is stale and the reader tries another one. If the hint is absent, the reader reads the object on every replica.%

\subsection{Correctness}
\label{sec-correctness}

Two conditions must hold for every reference. {\bf C1.} All readers observe the same value: either the actual data or the default. {\bf C2.} If a write is acknowledged, readers observe its data.

\absname\ ensures both because every write to a data object is a conditional create, and only one of them succeeds. Thus, the object holds a single value, which all readers see (C1). A write is acknowledged only if the writer's create is the one that succeeds, upon which the object holds the actual data (C2). \qname\ ensures both because any \qname\ execution is a valid Paxos execution, and Paxos chooses only a single value~\cite{lamport2001paxos}. \qname\ differs from Paxos in only two ways. (i) Proposers perform the acceptor steps. This is safe because a proposer updates a replica using a conditional write, which succeeds only if the replica has not changed since the proposer read it; each step thus takes effect atomically, as it would at an acceptor. (ii) The writer skips the prepare round. This is safe because the writer has the lowest proposal number: there is no lower-numbered proposal for it to learn about or block, and its conditional create fails on any replica that has promised a higher-numbered one. Readers return only a chosen value (C1), and a write is acknowledged only after its data is chosen (C2). We have also proved in Lean~\cite{lean4, veil} that \absname\ and \qname\ satisfy C1 and C2.

\section{Implementing \approachnamenormal\ Systems}
\label{sec-design}

We have built a streaming engine and a version control system using the \approachname\ approach. Both systems also support pessimistic reference publishing, which we use as a baseline.

\subsection{A \approachnamenormal\ Streaming Engine}
\label{sec-design1}

The streaming engine has three components: brokers, a metadata server, and clients (producers and consumers). To produce, clients send records to a broker, which batches records across clients into a single data object. A batch can contain records for many stream partitions; within an object, each partition's records occupy a contiguous byte range. A broker writes a batch to the object store once it reaches a configurable size or timeout. Our implementation supports two data planes: with S3, a data object is a single S3 object and uses \absname; with S3 Express, it is written to three availability zones and uses \qname.

For each data object, a broker sends the metadata server a commit request in parallel with the data write. The request includes the object name and, for each partition, its byte range and record count. To support idempotent producers, common in Kafka-like systems~\cite{kafka}, it also includes each producer's ID and sequence number range. The metadata server batches commit requests from all brokers up to a configurable size or time limit and writes each batch as one entry in the metadata WAL. Many WAL writes can be in flight, but entries are applied in log order. When applying an entry, the server assigns the next stream positions to each partition's records, records the references that map these positions to byte ranges in the data object, and returns the positions to the brokers. The server keeps this mapping in an in-memory Pebble~\cite{pebble} key-value store, a cache that can be rebuilt from the WAL.

We implement three WAL backends. (1) {\em S3 Standard:} each entry is an object keyed by its WAL sequence number (WSN). The server claims a WSN by conditionally creating the object. If the create fails, the server reads the object and, if it holds another entry, retries at the next WSN. Thus, even if two metadata servers write at once (e.g., during failover), each WSN holds a single entry. (2) {\em DynamoDB:} each entry is an item with the WSN as its sort key, claimed with a conditional PutItem~\cite{dynamodb-putitem}. (3) {\em S3 Express:} since S3 Express writes to one availability zone, each WAL entry is written to three different zones. To correctly build a WAL atop S3 Express, we implement QuorumLogDrive from the LogDrive paper~\cite{logdrive}.

To consume, a client sends a partition name and position to a broker. The broker obtains the reference from the metadata server and range-reads the records from the data object. In \approachname, the data object may not exist yet. The broker then retries the read until a timeout, after which it resolves the reference to a {\em no-op} (\sref{sec-idea}); consumers skip over no-ops~\cite{lazylog, speclog, corfu}.

\subsection{A \approachnamenormal\ Version Control System (VCS)}
\label{sec-design2}

Our VCS largely resembles Cursor Continuity~\cite{cursorgit}. Stateless Git servers serve push and fetch requests from clients and keep all repository state on S3; servers keep a local copy of the repository but only as a cache. Like a broker in streaming, a Git server batches pushes from many clients into a single data object, which holds their Git packfiles. Unlike the streaming engine, however, the VCS has no separate metadata server. The metadata WAL is a per-repository S3 object called the {\em manifest}, which holds one entry per data object in sequence order; the Git servers update it directly using conditional writes. Each entry is a reference to a data object, and the sequence of entries defines the repository's history.

A push begins with the {\em ref advertisement}: the server sends the client the branch tips, after checking whether the manifest has changed since the last version it saw. The client then sends the Git objects it adds (commits, trees, and blobs) as a packfile, with a ref update (old and new commit ids) for the pushed branch. The server syncs with the manifest again, indexes the packfile, checks that every object the new commit depends on exists, and adds the push to a batch. It batches only pushes to distinct branches, because two pushes to the same branch build on the same tip and only one can move it. Further, the server does not close a batch at a fixed size or timeout. Because a manifest update is conditioned on the manifest's current version, a server has only one update outstanding; it thus keeps a batch open while another batch is waiting to update the manifest, batching as many pushes as possible.

Once a batch closes, the server conditionally creates its data object and updates the manifest in parallel, acknowledging the pushes once both complete. Unlike in streaming, metadata updates are not batched separately: one manifest update publishes the reference for all pushes in the batch, without waiting at a metadata server. The update is still a slow S3 write, however, and overlapping it with the data write reduces push latency. The data object contains the packfile data, its index, and each push's ref update. The manifest entry contains the reference (the object name), a sequence number, and the branches the batch updates with their old commit IDs. The server adds the entry with a compare-and-swap (CAS) that succeeds only if the manifest's ETag~\cite{s3-conditional-writes-etag} matches the one it last read. If another server has updated the manifest, the CAS fails; the server examines the entries added since its last sync. If the updates touch only branches disjoint from those in its batch, none of the batch's branches has moved, and the server retries the CAS without reading the new entries' data objects. A push whose branch has moved, however, is rejected; the client fetches and pushes again, as in standard Git.

To serve a fetch, a Git server applies the new manifest entries by installing the packfiles from the corresponding data objects. If a data object does not exist, after a timeout, the server resolves the reference (\sref{sec-idea}). The default here is an {\em empty commit} atop each branch that the batch updates: a commit whose parent is the branch's old commit and whose tree is its parent's tree. The server can construct this default because the manifest entry names these branches and their old commit IDs; it conditionally creates the data object with it.

\noindent
\textbf{Coding Agent Use.} The high-level ideas and design (including low-level) are solely ours. We took Claude Code's help only in implementation: to plan and write code (which we reviewed and revised), and to write tests and the Lean proof.
\section{Evaluation}
\begin{figure*}[t]
    \centering
    \captionsetup[subfloat]{farskip=0pt,captionskip=0pt}
    \begin{minipage}[b]{5.16in}
        \centering
        \subfloat[Breakdown\label{fig-ev-append-breakdown}]{%
            \includegraphics{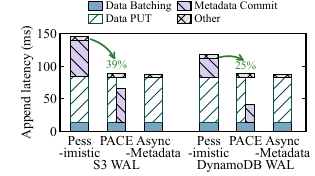}}%
        \subfloat[CDF\label{fig-ev-append-cdf}]{%
            \includegraphics{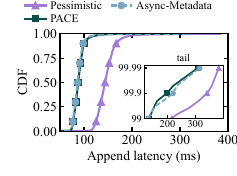}}%
        \subfloat[Latency vs.\ Throughput\label{fig-ev-throughput}]{%
            \includegraphics{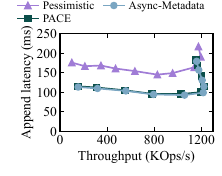}}
        \mycaption{fig-eval-append}{Append Latency.}{}
    \end{minipage}%
    \hfill%
    \begin{minipage}[b]{1.75in}
        \centering
        \includegraphics{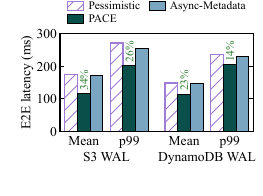}
        \mycaption{fig-eval-e2e}{E2E Latency.}{}
    \end{minipage}
\end{figure*}

We evaluate \approachname{} in depth with the streaming engine and show that its benefits extend to the VCS. In streaming, we first measure the append (\S\ref{sec-eval-append}) and end-to-end latency (\S\ref{sec-eval-e2e}) benefits, and analyze whether they hold with a composed-quorum data plane (\S\ref{sec-eval-quorum}). We then study the cost-latency tradeoff (\S\ref{sec-eval-dynamo}) and compare resolution timeout policies under data-write failures (\S\ref{sec-eval-grace}).
Next, we examine how delayed data writes affect end-to-end latency (\S\ref{sec-eval-delay}) and analyze reader-resolution time (\S\ref{sec-eval-qdelay}). Finally, in the VCS, we examine the push (\S\ref{sec-eval-push}) and push-to-fetch (\S\ref{sec-eval-pushfetch}) latency benefits.

\noindent
\textbf{Streaming Engine Setup.} We have five brokers, each on a c5.large~\cite{awsc5} instance in a different availability zone (AZ) in AWS, and a metadata server on a c5.xlarge instance; clients are spread across AZs.
Brokers store data either in S3 or in three S3 Express buckets in different AZs. With S3, the metadata WAL is on S3 or DynamoDB; with S3 Express, it is either QuorumLogDrive~\cite{logdrive} over S3 Express buckets or DynamoDB.
We compare \approachname{} against {\em Pessimistic}, which commits metadata after the data write completes, and {\em Async-Metadata}, which acknowledges writes once data is durable and commits metadata asynchronously.
Clients append 1\,KB records, which brokers batch for up to 50\,ms or 4\,MB; the metadata server batches commits for 30\,ms with S3 data plane and 15\,ms with S3 Express data plane.

\noindent
\textbf{VCS Setup.} We run a Git server on a c5.xlarge instance, with clients on another c5.xlarge instance in the same AZ; repository data and metadata are in an S3 bucket.
We use the branch workload of ForgeMark~\cite{forgemark}, a Git benchmark that models AI coding agents pushing code concurrently: each agent repeatedly pushes a single commit, changing 1--10 files of 2\,KB each, to its own branch in a shared repository.

\subsection{Append Latency Benefits}
\label{sec-eval-append}

We first demonstrate append latency benefits.
We run an append-only workload at 1M appends/s, with an S3 data plane and the metadata WAL on S3 or DynamoDB. Figure~\ref{fig-ev-append-breakdown} shows the results. Batching and writing data take $\sim$83ms in both configurations. Committing metadata takes $\sim$53ms on S3 WAL and $\sim$29ms on DynamoDB WAL.

With the S3 WAL, \approachname{} reduces average append latency by 39\% compared to Pessimistic. This is because Pessimistic writes the data and the metadata sequentially on the critical path, whereas \absnameplain{} enables \approachname{} to safely overlap the two writes. Although Async-Metadata removes the metadata commit from the critical path, \approachname{} remains within 2\% of its latency, and thus offers the same append latency benefits while preserving strong ordering guarantees. A WAL on DynamoDB commits metadata faster than a WAL on S3, lowering Pessimistic's latency. However, the commit still follows the data write. Thus, \approachname\ reduces append latency by 25\%, while staying within 1\% of Async-Metadata.

Next, we analyze the append latency benefits with the S3 WAL in more detail. Figure~\ref{fig-ev-append-cdf} shows that \approachname's benefits hold across the latency distribution. \approachname\ reduces p99 latency by 38\% compared to Pessimistic, and remains within 3\% of Async-Metadata. Figure~\ref{fig-ev-throughput} shows that \approachname's latency benefits hold as the load increases.\footnote{Below saturation, latency decreases slightly with load in all systems because data batches fill faster, which reduces the batching time.} All systems saturate at $\sim$1.2M appends/s (limited by broker CPU), where \approachname's latency is 1.9$\times$ lower than Pessimistic's and matches Async-Metadata's.

\subsection{End-to-End Latency Benefits}
\label{sec-eval-e2e}

We next measure end-to-end (e2e) latency: the time between when a writer produces a record and when a consumer can read it. Readers poll the stream tail to consume records as soon as they appear. Figure~\ref{fig-eval-e2e} shows the average and p99 e2e latency for the three systems at 900K appends/s. With the WAL on either S3 or DynamoDB, Pessimistic incurs high e2e latency as readers cannot consume records until the metadata reference is published, which occurs after the data write. Although Async-Metadata offers append-latency benefits, it does {\em not} reduce e2e latency: it still publishes the reference after the data write, only after which records can be consumed. In contrast, \approachname{} publishes the reference while the data write is in progress; readers thus see the reference early and read the data object as soon as it becomes available in S3. Thus, compared to Pessimistic, \approachname{} reduces the average e2e latency by 34\% and 23\% with the WAL on S3 and DynamoDB, respectively. It also reduces the p99 e2e latency. Overall, \approachname{} is the only system that lowers {\em both} append and e2e latency.

\begin{figure}[t]
    \centering
    \captionsetup[subfloat]{farskip=0pt,captionskip=0pt}
    \subfloat[Breakdown\label{fig-ev-express-append}]{%
        \includegraphics{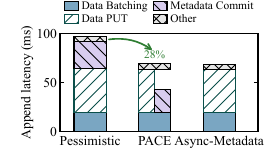}}%
    \hfill%
    \subfloat[E2E Latency\label{fig-ev-express-e2e}]{%
        \includegraphics{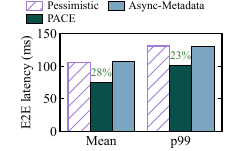}}
    \mycaption{fig-eval-quorum}{Quorum Data Plane.}{}
\end{figure}

\begin{figure*}[t]
    \centering
    \begin{minipage}[b]{2.36in}
        \centering
        \includegraphics{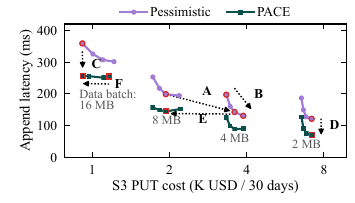}
        \mycaption{fig-eval-cost}{Cost--Latency Tradeoff.}{}
    \end{minipage}%
    \hfill\hspace{-0.1in}%
    \begin{minipage}[b]{2.6in}
        \centering
        \includegraphics{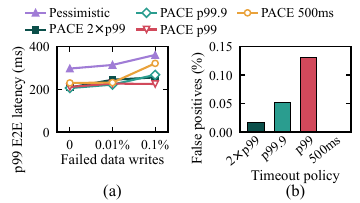}
        \mycaption{fig-ev-failure-rate}{Reader Timeouts under Failures.}{}
    \end{minipage}%
    \hspace{-0.1in}\hfill%
    \begin{minipage}[b]{2.05in}
        \centering
        \includegraphics{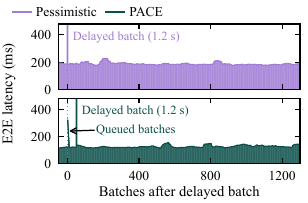}
        \mycaption{fig-ev-failure-standard}{Delayed Data Write.}{}
    \end{minipage}
\end{figure*}

\subsection{Benefits with a Composed-Quorum Data Plane}
\label{sec-eval-quorum}
We now evaluate \approachname{} with a composed-quorum data plane consisting of three S3 Express buckets in different AZs. The metadata WAL is QuorumLogDrive over S3 Express buckets.
Figure~\ref{fig-ev-express-append} shows the append latency breakdown under an append-only workload at 600K appends/s. Batching and writing data to S3 Express take $\sim$64ms, while committing metadata takes $\sim$26ms. By overlapping these operations, \approachname{} reduces append latency by 28\% compared to Pessimistic. \approachname{} also approximates Async-Metadata's latency, while offering stronger ordering guarantees, since the slower data write operation determines the latency in both systems. Consistent with the S3 results (\sref{sec-eval-e2e}), \approachname{} reduces average and p99 e2e latency by 28\% and 23\% compared to Pessimistic, while Async-Metadata again offers no e2e benefit (Figure~\ref{fig-ev-express-e2e}). We see similar benefits with a DynamoDB metadata WAL (not shown). Here, \approachname{} reduces append latency by 20\%, and the average and p99 e2e latency by 24\%, compared to Pessimistic.

\subsection{Cost-Latency Tradeoff}
\label{sec-eval-dynamo}
The previous results compare performance under a fixed setting (and cost). We now explore the cost-latency tradeoff of Pessimistic and \approachname{}, with both data and the metadata WAL on S3. Two parameters determine both: the data batch size and metadata batch timeout. Smaller data batches and shorter metadata timeouts lower latency, but increase the number of S3 writes and thus the cost. Figure~\ref{fig-eval-cost} shows the average append latency and monthly S3 request cost of both systems at 1M appends/s. We use four data batch sizes (2, 4, 8, and 16MB), each shown as a separate curve; along a curve, the metadata timeout decreases through 100, 50, 30, and 15ms (left to right).

\noindent
\textbf{Pessimistic trades cost for latency.} With a 30ms metadata batch timeout, halving data batch size from 8 to 4MB lowers Pessimistic's latency from 199 to 143ms, but increases request cost by 85\% (arrow A in the figure). Similarly, with 4MB batches, reducing metadata batch timeout from 100 to 15ms lowers its latency from 198 to 131ms, at 16\% higher cost (B).

\noindent
\textbf{\approachname{} offers a better tradeoff.} For the same cost, \approachname{} offers 29\% lower latency than Pessimistic in the cheapest configuration (C), and 42\% lower latency in the most expensive one (D). For the same latency, \approachname{} costs less: its 8MB-batch latency matches Pessimistic's 4MB-batch latency (145 vs.\ 143ms) at 46\% lower request cost (E). Furthermore, with large batches, \approachname{} can lower its cost with no latency penalty. With 16MB batches, raising the timeout from 15 to 100ms lowers \approachname's cost by 21\%; Pessimistic's latency increases from 302 to 359ms, whereas \approachname's remains the same (255ms vs.\ 256ms; F). This is because the data write takes longer here, and \approachname{} waits only for the slower one.
Overall, Pessimistic must pay more for lower latency, whereas \approachname{} offers lower latency at the same cost and lower cost at the same latency.

\subsection{Reader Timeout Policies}
\label{sec-eval-grace}
In \approachname, readers wait for a timeout before resolving a dangling reference. A short timeout causes false positives: it fences healthy writers whose data writes are merely slow, and these writes must then be retried. A long timeout, in contrast, stalls readers when a write has actually failed. We now compare timeout policies, and examine whether \approachname{}'s e2e latency benefits hold when data writes fail. We run \approachname{} and Pessimistic with data and the metadata WAL on S3. Brokers fail each data write independently with probability 0, 0.01\%, or 0.1\%. In \approachname{}, a failed write leaves a dangling reference that readers must resolve; in Pessimistic, its reference is never published. For \approachname{}, we evaluate four policies: a static timeout of 500ms, and three adaptive policies that set it to the p99, the p99.9, or twice the p99 of a sliding window of recent S3 write latencies. Figure~\ref{fig-ev-failure-rate} shows (a) the p99 e2e latency and (b) the false positive (FP) rate when no data writes fail. The FP rate is the fraction of successful data writes whose reference a reader started to resolve. We make three observations.

First, short timeouts increase FPs. The p99 policy sets the timeout within the tail of S3 write latency, so readers start resolving 0.13\% of successful writes. The p99.9 policy lowers this to 0.05\%, and twice the p99 to less than 0.02\%. The static 500ms timeout causes almost none. Second, long timeouts reduce FPs, but each failed write stalls readers longer. With up to 0.01\% failures, such stalls are too rare to affect the p99 e2e latency, even with the static timeout. A long static timeout is thus reasonable when failures are very rare. With 0.1\% failures, however, the static policy's p99 latency rises well above the adaptive policies'. Third, \approachname{} retains its benefits under failures. Unlike in Pessimistic, a failed write in \approachname{} stalls the readers behind its dangling reference. However, as failures are rare, these stalls delay only a few records. With every policy and failure probability, \approachname{}'s average (not shown) and p99 e2e latency is
lower than Pessimistic's.
Overall, a timeout of twice the p99 of recent latencies offers a good balance: it causes few FPs while keeping stalls short when writes fail.

\begin{figure*}[t]
    \centering
    \begin{minipage}[b]{2.95in}
        \centering
        \includegraphics{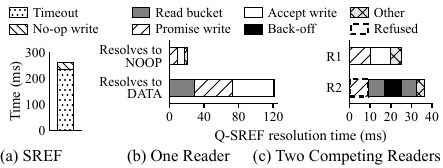}
        \mycaption{fig-ev-qdelay}{Resolution Breakdown.}{}
    \end{minipage}%
    \hfill%
    \begin{minipage}[b]{2.25in}
        \centering
        \includegraphics{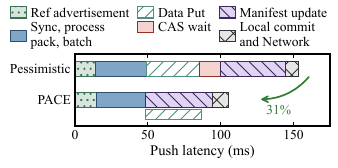}
        \mycaption{fig-eval-push}{Push Latency.}{}
    \end{minipage}%
    \hfill\hspace{-0.25in}%
    \begin{minipage}[b]{2.0in}
        \raggedleft
        \includegraphics{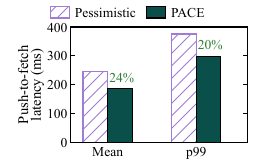}
        \mycaption{fig-ev-git-pushfetch}{Push-to-Fetch Latency.}{}
    \end{minipage}
\end{figure*}

\subsection{Effect of Delayed Writes}
\label{sec-eval-delay}
We next examine how a delayed data write affects e2e latency. We run \approachname{} and Pessimistic with data and the metadata WAL on S3, and delay a single data write by 1s. Figure~\ref{fig-ev-failure-standard} shows the e2e latency of the batches around the delayed batch. Pessimistic publishes a reference only after its data write completes, so the delay affects only the delayed batch, whose e2e latency rises to 1.2s. In \approachname{}, however, the reference to the delayed batch is published before its data arrives. The reader thus finds a dangling reference, waits for the timeout, and then resolves it to a no-op. Meanwhile, the batches behind it queue up; their e2e latency rises. Once the no-op is written, the queue drains and latency returns to normal. The writer finds its conditional write rejected and writes the batch again under a new reference. This batch's e2e latency includes the 1s delay and is thus 1.2s, as in Pessimistic. Thus, a delayed write in \approachname{} delays the affected batch as in Pessimistic, and stalls the few batches behind it for a short, bounded period.

\subsection{Resolution Breakdown}
\label{sec-eval-qdelay}

We now examine the time to resolve dangling references (Figure~\ref{fig-ev-qdelay}). First, with \absname{} (a), the reader in \S\ref{sec-eval-delay} waits 235ms for the timeout and takes 25ms to write the no-op. Next, with \qname{} (b, c), we delay a data write on some or all of the three S3 Express buckets and show the time that a reader spends resolving the reference after its timeout expires.

\noindent
\textbf{One reader.} Figure~\ref{fig-ev-qdelay}(b) shows two cases in which a single reader resolves a reference. In the first, the data write is delayed on all three replicas, so no replica holds an accepted value. The reader gets promises from a majority and has the default no-op accepted. Since both rounds only write small objects, resolution finishes in 21ms. In the second, the data write has reached one replica, which is among the majority that promise to the reader. The reader thus proposes the writer's data object instead of the no-op, and the reference resolves to the data in 122ms. This is slower because the 4MB object is transferred three times: the reader reads it from the replica that holds it (29ms), rewrites it with the raised promised number (44ms), and writes it again in the accept round (46ms).

\noindent
\textbf{Two competing readers.} Figure~\ref{fig-ev-qdelay}(c) shows two readers, R1 and R2, resolving a dangling reference concurrently. Both start resolving around the same time, and each issues conditional writes with its own promise. R1's writes succeed on a majority, whereas R2's are refused. R1 then sends its accept writes and has its value accepted in 25ms. Meanwhile, R2 reads the replicas to learn why its promise was refused and finds R1's promise. Since no value has been accepted yet, R2 backs off briefly instead of retrying right away, which would disrupt R1's accept round. When it reads the replicas again, a majority show R1's value as accepted, which R2 returns.%

\subsection{Push Latency in VCS}
\label{sec-eval-push}

We now evaluate push latency in the VCS. Clients push concurrently, each to its own branch. Figure~\ref{fig-eval-push} breaks down the average push latency for the two systems at the same load ($\sim$76 pushes/s). In both systems, a push first spends $\sim$14ms on the ref advertisement and 33--35ms syncing with the manifest, indexing the packfile, and waiting for its batch to close ({\em Sync, process pack, batch} in the figure). Pessimistic writes the data object ({\em Data Put}, 36ms), waits for the previous batch's manifest update to complete ({\em CAS wait}, 15ms), and then updates the manifest with a CAS (44ms). In contrast, \approachname{} creates the data object (39ms) and updates the manifest (46ms) in parallel, reducing push latency by 31\%, from 153 to 105ms.

\subsection{Push-to-Fetch Latency in VCS}
\label{sec-eval-pushfetch}

We next examine push-to-fetch latency: the time from the start of a push until an independent reader has fetched the commit. This metric matters, especially for agentic workloads~\cite{openai-git}: agents collaborating through a repository, and automated build systems (e.g., CI jobs that fetch each pushed commit), must wait until a new commit becomes available to read. In this workload, each branch has one reader that fetches it continuously from the Git server. As shown in Figure~\ref{fig-ev-git-pushfetch}, \approachname{} reduces the average push-to-fetch latency by 24\% and the p99 by 20\% compared to Pessimistic. This is because publishing references optimistically makes pushes readable sooner.

\section{Related Work}
\label{sec-related}

\noindent
\textbf{Parallel Data and Metadata Writes.} Prior work has explored writing data and metadata in parallel. Local file systems~\cite{ChidambaramEtAl12-NoFS, optfs} do so and detect if metadata is pointing to missing data after a crash, at which point the writer has definitely failed and need not be fenced.
Cheetah~\cite{cheetah} and LazyLog~\cite{lazylog} write data and metadata in parallel; SDPaxos~\cite{sdpaxos} performs durability and ordering in parallel. But these systems do so on their own servers that run protocol logic to handle failed data writes (e.g., by discarding those entries or filling them with no-ops), unlike the passive object stores that \approachname\ builds upon.
Giza~\cite{giza} writes data and metadata in parallel atop cloud blob and table stores. However, a reader that finds the data missing skips it without fencing the writer and returns the previous committed version. This is valid for object stores like Giza but not for streams or version control, which order records and commits: a write that completes later would cause readers to observe different histories (\sref{sec-idea}). \approachname's readers thus fence the writer and resolve the reference stably.

\noindent
\textbf{Techniques in \qname.} Like Disk Paxos~\cite{disk-paxos} and Giza~\cite{giza}, \qname\ has Paxos proposers perform the acceptor's checks. Giza~\cite{giza} lets any client skip the first round~\cite{lamport2006fast} and thus needs a larger quorum and falls back to two rounds if a single replica is unavailable. In \qname, only the writer skips the first round, and thus a majority suffices. Mencius~\cite{mencius} and EPaxos~\cite{epaxos} let a designated proposer skip the first round by statically assigning instances to servers; WormSpace~\cite{wormspace} similarly offers an unsafe write for applications that ensure a single writer. \qname\ builds on this insight but needs no such assignment: in object-store-backed systems, each data object {\em naturally} has a single writer, which names the object and publishes its reference; every other proposer is a reader that only resolves this reference. LogDrive~\cite{logdrive} composes a log from a quorum of S3Express buckets. However, it does not leverage conditional writes and uses a separate seal bit to fence writers. Using this idea to realize \qname\ would be inefficient: it would require checking a per-object seal bit on every write and read.

\noindent
\textbf{Hole Filling.} Prior work~\cite{sdpaxos, mencius,lazylog, corfu} also fills holes (e.g., with no-op) to handle slow or failed writers. While \absname\ also fills the holes from failed data writes, it does so atop unmodified object stores using only their conditional writes, and with application-specific defaults like an empty commit. This also offers a critical benefit in our new context: publishing the reference in parallel with the data write and having readers resolve dangling references lets us achieve low latency without trading off cost by still using a WAL-based metadata layer.

\noindent
\textbf{WORs.} Our work views each data object as a WOR. WormSpace~\cite{wormspace} also realizes the power of WOR and builds consensus and atomic commit atop it. WormSpace realizes WORs with its own servers. Cornus~\cite{cornus} realizes non-blocking two-phase commit using conditional writes of cloud storage. However, Cornus assumes the cloud storage service to internally be fault tolerant and provide WOR, whereas with \qname, we compose a fault-tolerant WOR atop individual single-zone WORs. Further, unlike these systems, we leverage WOR semantics to publish references eagerly to reduce latency in object-store-backed systems.

\noindent
\textbf{Low Latency atop Object Storage.} BtrLog~\cite{btrlog} and NCL~\cite{splitft} reduce data plane latency atop cloud storage by first replicating writes within the compute. However, this incurs expensive cross-AZ transfers. Further, they do this only for the log of a single database or application instance, not large-scale systems with separate metadata and data layers.

\section{Conclusion}
\label{sec-conc}

\approachname\ makes object-store-backed systems fast, operationally simple, cheap, and strongly consistent. It achieves this by running the metadata layer as a WAL atop cloud storage, publishing references optimistically, and by having readers stably resolve the resulting dangling references with \absname.

\vspace{0.1in}
\noindent
\textbf{Acknowledgments.} This material was supported by funding from NSF grants CNS-2340218, CNS-2339784, IIS 2551556, IIDAI grants, as well as gifts from Google, NetApp, and TigerBeetle. This material is also based upon work supported by the NSF Graduate Research Fellowship Program under Grant No. DGE 2146756. Any opinions, findings, and conclusions or recommendations expressed in this material are those of the authors.
{
   \bibliographystyle{plain}

   \bibliography{all-defs,ds,urls,all-confs}
}

\end{document}